\documentclass[
    aps, prb,
    superscriptaddress, 
    showkeywords,
    reprint,
    longbibliography,
    amsmath,amssymb,floatfix.xcolor=table
    ]{revtex4-2}

\usepackage{url}

\usepackage[utf8]{inputenc}
\usepackage{ulem}
\usepackage{amsmath}
\usepackage{amssymb}

\usepackage[T1]{fontenc} 
\usepackage[LGR,T1]{fontenc}

\usepackage{textgreek}
\DeclareUnicodeCharacter{03B4}{\textdelta}
\usepackage{graphicx}
\usepackage[separate-uncertainty=true]{siunitx}
\usepackage{newunicodechar}
\newunicodechar{̈}{\"{}}
\usepackage{textcomp}
\usepackage[table]{xcolor} 
\definecolor{lightgray}{gray}{0.9}
\definecolor{lightblue}{rgb}{0.8, 0.9, 1}

\usepackage{xcolor}

\usepackage{hyperref}

\DeclareUnicodeCharacter{2215}{\\} 

\makeatletter
\def\maketitle{
	\@author@finish
	\title@column\titleblock@produce
	\suppressfloats[t]}
\makeatother

\newcommand{\beginsupplement}{
		\setcounter{page}{1}
		\setcounter{section}{0}
		\renewcommand{\thesection}{S\arabic{section}}%
		\setcounter{table}{0}
		\renewcommand{\thetable}{S\arabic{table}}%
		\setcounter{figure}{0}
		\renewcommand{\thefigure}{S\arabic{figure}}%
		\setcounter{equation}{0}
		\renewcommand{\theequation}{S\arabic{equation}}%
		}

\newcommand{\iitm}{Department of Physics, Indian Institute of Technology Madras, Chennai 600036, India}
\newcommand{\forg}{Functional Oxides Research Group, Department of Physics, Indian Institute of Technology Madras, Chennai 600036, India}

\newcommand{\papertitle}{Giant Rashba-type spin splitting and high-mobility transport at the $\text{SrTaO}_3/\text{SrTiO}_3$ heterointerface}

\begin{document}
	
	\title{\papertitle}
    \author{Yasar K. Arafath}
		\affiliation{\iitm}
        \affiliation{\forg}

        \author{Sarath Mohan}
		\affiliation{\iitm}     

        \author{P.N. Santhosh}
		\affiliation{\iitm}
        \affiliation{\forg}
        
        \author{Prasanta Kumar Muduli}
	    \email{prasanta.muduli@physics.iitm.ac.in}
		    \affiliation{\iitm}
            \affiliation{\forg}
	
	\begin{abstract}
		
Heterointerfaces of 5d transition metal oxides offer a highly promising platform for emergent quantum phenomena; however, achieving high carrier mobility simultaneously with giant spin-orbit coupling (SOC) remains a major experimental challenge.
In this work, we report the observation of giant Rashba spin splitting and ultra-high carrier mobility in epitaxial SrTaO$_3$ (STA) thin films grown on SrTiO$_3$ (STO) substrate.
We observe a giant positive magnetoresistance approaching 1200\% at 2~K (9~T) in the coherently strained films deposited under optimized oxygen-deficient conditions.
Non-linear Hall effect measurements at low temperatures reveal multi-channel conduction, uncovering the presence of a high-mobility hole-like interfacial two-dimensional gas (2DEG) with an exceptionally high carrier mobility of $\sim 3000\text{ cm}^2\text{V}^{-1}\text{s}^{-1}$, conducting in parallel with the electron-like STA bulk and oxygen-deficient STO substrate. 
Furthermore, low-field magnetoresistance measurements exhibit a pronounced weak antilocalization (WAL) effect. Analysis of the WAL data using the Hikami-Larkin-Nagaoka model yields a giant interfacial Rashba spin-orbit coupling parameter of $\alpha_R \approx 1.2 \times 10^{-12} \text{ eV}\cdot\text{m}$, ranking among the highest reported for oxide heterointerfaces.
These results establish STA/STO as a high-mobility platform with exceptionally strong spin-orbit coupling, offering new pathways for oxide-based spin-orbitronic devices.

	\end{abstract}
	
	
\maketitle
	
\section{Introduction}

Over the past few decades, all-oxide spintronics and quantum technology initiatives have gained significant momentum, exploiting the coupled charge, orbital, and spin degrees of freedom inherent to oxide materials~\cite{Wang2022,Levy2002}. Perovskite transition metal oxides (TMOs) represent an exceptionally rich playground in this effort, hosting exotic quantum phases ranging from high-temperature superconductivity and colossal magnetoresistance to non-trivial topological orders and Mott insulating states~\cite{Okamoto2025-rev,Chakhalian2014,Zhang2019,Imada1998}. A key challenge in quantum material design lies in balancing electron correlations against spin-orbit coupling (SOC) effects. The $3d$ TMOs excel in strong correlation physics but lack significant SOC, whereas $4d$ and $5d$ TMOs host strong SOC alongside tunable correlation strengths. This makes $4d/5d$ TMOs an increasingly important platform for realizing novel topological states and advancing spintronic functionalities~\cite{Han2024}. Consequently, $AB\text{O}_3$ perovskites incorporating $4d/5d$ transition metals at the $B$-site (e.g., $A = \text{Sr}, \text{K}$; $B = \text{Nb}, \text{Ta},\text{Ir}, \text{Mo}$) represent a promising material class for topological spintronics~\cite{Trier2021,He2021,Frey2020}. Among $4d/5d$ transition metal oxides, $\text{SrIrO}_3$ (SIO) and $\text{SrNbO}_3$ (SNO) have emerged as prototype model systems for probing topological phases~\cite{Chen2015,Mohanta2021,Song2026}. The prototype $5d$ system SIO exhibits Dirac/Weyl semimetallicity, whereas $4d$ SNO displays a Dirac semimetal state when constrained to an orthorhombic structure with $a^-a^-c^+$ octahedral tilting~\cite{Ok2021,Ithineni2026,Chikina2025}. Especially, as the perovskite phases of many $4d/5d$ oxides are thermodynamically metastable in bulk, epitaxial thin-film growth is essential to stabilize these correlated topological quantum states~\cite{Hirai2015}.\\

Beyond their non-trivial topological features, $4d/5d$ TMOs exhibit ultra-high room-temperature electrical conductivities that are comparable to those of elemental metals~\cite{Biswas2023}. For instance, perovskite $\text{SrMoO}_3$ possesses one of the lowest reported room-temperature resistivities among oxides ($\rho$ $\approx 5\text{--}7\,\mu\Omega\cdot\text{cm}$), outperforming conventional high SOC metals such as platinum and palladium~\cite{Nagai2005,Rimal2026}. Furthermore, moderate electron-electron correlations in these systems push the plasma frequency below optical frequencies; thus, these metallic oxides remain transparent in the visible-to-ultraviolet regime. This rare combination of metallic conductivity and broad optical transmittance positions these correlated oxides as compelling candidates for transparent conducting electrodes and next-generation optospintronics devices~\cite{Zhang2015}.\\

For spintronic applications, $5d$ TMOs often preferred compared to their $3d$ (or $4d$) counterparts owing to their higher atomic number ($Z$), which strongly scales with the SOC strength ($\xi \propto Z^4$)~\cite{Chen2021,Chen2021}. A notable example is $\text{SrIrO}_3$, which has been extensively studied for spintronic devices due to its exceptionally large spin Hall angle~\cite{Everhardt2019,Wang2019}. Similarly, perovskite $\text{KTaO}_3$ (KTO) has attracted significant interest because of the strong SOC imparted by Ta; however, potassium volatilization at high growth temperatures complicates the synthesis of stoichiometric KTO thin films~\cite{Arafath2026,Gupta2022,Gariglio2018}. Perovskite $\text{SrTaO}_3$ (STA) overcomes these growth limitations by incorporating non-volatile Sr while maintaining Ta-induced SOC.
To date, the epitaxial growth of STA on single-crystal $\text{SrTiO}_3$ (STO) and KTO substrates has been reported in only a limited number of studies~\cite{Zhang2021-smallSc,Zhang-PRB-2023,Okuma2024}. These initial reports indicate that achieving high-quality perovskite STA thin films requires precise control over the growth temperature and oxygen partial pressure to stabilize  $\text{Ta}^{4+}$ valence state--which supplies the itinerant electrons necessary for metallic transport--while suppressing $\text{Ta}^{5+}$ species associated with insulating phases. Consequently, systematically mapping how growth parameters govern the electrical conductivity and SOC of STA films remains essential to understand the microscopic origin of ultra-high conductivity in $5d^1$ perovskites. Remarkably, depositing STA on STO generates a high-mobility two-dimensional electron gas (2DEG) at the STA/STO interface via interfacial charge transfer~\cite{Zhang2021-smallSc}. Because spatial inversion symmetry is intrinsically broken at this heterointerface, it is expected to host robust Rashba-type spin splitting and Fermi-surface spin-momentum locking. A distinguishing feature of the STA/STO system is that it directly couples a metallic bulk overlayer to the interfacial 2DEG, in stark contrast to conventional $\text{LaAlO}_3/\text{SrTiO}_3$ (LAO/STO) or $\text{AlO}_x/\text{KTaO}_3$ (ALO/KTO) heterostructures, where an insulating cap restricts direct electrical access to the interface~\cite{Ohtomo2004-LAO-STO,VicenteArche2021}.
Although oxide 2DEGs typically exhibit smaller Rashba coefficients than semiconductor heterostructures, the heavy $5d$ Ta environment in STA/STO is anticipated to yield an exceptionally large Rashba parameter ($\alpha_{\text{R}}$). Nevertheless, experimental quantification of its Rashba SOC strength and spin-to-charge conversion efficiency has been reported in only a limited number of studies~\cite{Okuma2024}.
Beyond growth optimization, substrate-induced epitaxial strain provides an effective route for tuning $\text{Ta--O--Ta}$ bond angles and oxygen octahedral rotations. Given that strain engineering has already unlocked topological phases in its $4d$ counterpart SNO~\cite{Ok2021,Song2026,Chikina2025}, a systematic experimental study of how thickness-dependent strain governs carrier density, mobility, and potential topological states in STA thin films is urgently needed.\\

In this paper, we report the experimental determination of the Rashba spin-orbit coupling parameter ($\alpha_{\text{R}}$) at the  STA/STO interface via comprehensive magnetotransport measurements on high-quality epitaxial STA thin films ($t \approx 8.3\text{--}56.8\text{ nm}$) grown on $\text{TiO}_2$-terminated STO substrates using pulsed laser deposition. By systematically varying oxygen deposition pressures, we resolve the microscopic link between oxygen vacancy formation and metallic transport. By analyzing low-field magnetoresistance (MR) within the framework of weak antilocalization (WAL) theory across a thickness series, we extract the temperature-dependent phase-coherence ($l_{\phi}$) and spin-orbit ($l_{\text{so}}$) relaxation lengths. Magnetotransport data reveal multi-carrier behavior, including a high-mobility hole-like interfacial two-dimensional gas (2DEG) at the STA/STO interface alongside transport contributions from  oxygen-deficient STO surface layer at low temperatures. The estimated Rashba parameter ($\alpha_{\text{R}} \sim 1.2 \times 10^{-12}\text{ eV}\cdot\text{m}$) exceeds values reported in other metallic oxide thin films, highlighting the STA/STO heterostructure as a promising platform for efficient spin-charge interconversion and non-linear magnetotransport applications.\\

\section{Experimental methods}
Epitaxial STA thin films were fabricated on single-crystal STO substrates via pulsed laser deposition. A polycrystalline $\text{Sr}_2\text{Ta}_2\text{O}_7$ target, synthesized using a conventional solid-state reaction, was used for ablation (see Supplementary Material Section~\ref{PLD target}). To ensure $\text{TiO}_2$ termination, the STO substrates were sequentially sonicated in acetone, ethanol, and deionized (DI) water, annealed at $925\,^\circ\text{C}$ for $2\text{ h}$, and subsequently etched in DI water at $70\,^\circ\text{C}$ to yield atomically flat surfaces (see Supplementary Material Section~\ref{TiO2 term}). Film growth was performed using a KrF excimer laser ($\lambda = 248\text{ nm}$) with a fluence of $\sim 1.7\text{ J/cm}^2$, a repetition rate of $3\text{ Hz}$, and a target-to-substrate distance of $5\text{ cm}$. Growth temperatures ($T_{\text{d}}$) and oxygen partial pressures ($p_{\text{O}_2}$) were varied in the ranges of $600\text{--}750\,^\circ\text{C}$ and $10^{-5}\text{--}10^{-3}\text{ Torr}$, respectively. Post-deposition, samples were cooled to room temperature at $10\,^\circ\text{C/min}$ under the growth atmosphere. Film thickness was calibrated against the laser pulse count via X-ray reflectometry (XRR). A thickness series ($8.3\text{--}56.8\text{ nm}$) was prepared under optimized conditions ($T_{\text{d}} = 750\,^\circ\text{C}, p_{\text{O}_2} = 3\times 10^{-5}\text{ Torr}$). Structural and crystalline quality were evaluated using high-resolution X-ray diffraction (XRD; Rigaku SmartLab II) via $\theta\text{--}2\theta$, rocking curve ($\omega$), $\phi$, and reciprocal space mapping scans with $\text{Cu } K_{\alpha 1}$ radiation ($\lambda = 1.5406\text{ \AA}$). Surface morphology and phase uniformity were characterized \textit{ex situ} via field-emission scanning electron microscopy (FESEM) and tapping-mode atomic force microscopy (AFM; Park Systems NX10). Compositional analysis was performed using X-ray photoelectron spectroscopy (XPS; Thermo Scientific system equipped with a monochromatic $\text{Al } K_{\alpha}$ source). Magnetotransport properties were measured using a Quantum Design Physical Property Measurement System (PPMS, $9\text{ T}$). Ohmic contacts were achieved by ultrasonically bonding aluminum wires directly to the film surface. Four-terminal magnetoresistance and Hall measurements were conducted on co-deposited bar-shaped (linear geometry) and square (van der Pauw geometry) samples.

\section{Results and discussion}
\begin{figure*}[htb]
    \centering
    \includegraphics[width=1.0\linewidth]{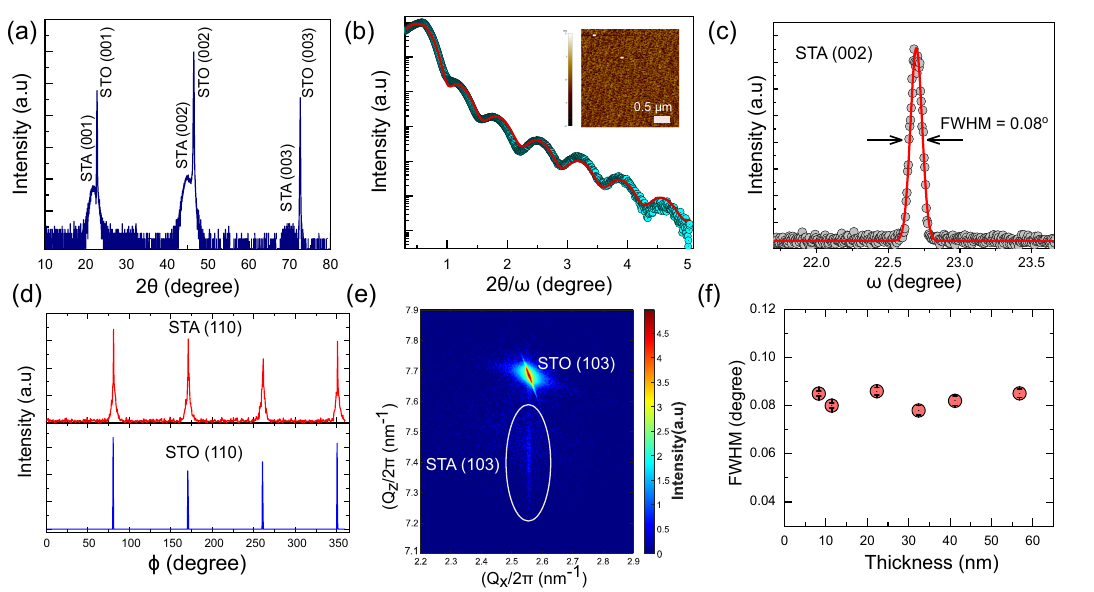}
    \caption{(a)  $\theta-2\theta$ XRD scan of a $41.2\text{-nm}$-thick STA film deposited under optimized conditions at $T_{\text{d}} = 750\ ^\circ\text{C}$ and an oxygen partial pressure of $p_{\text{O}_2} = 3 \times 10^{-5}\text{ torr}$.
    (b) X-ray reflectivity profile for a $11.4\text{-nm}$ STA film. The corresponding numerical simulation (solid red curve) is superimposed to determine film thickness and root-mean-square surface roughness. The inset shows the $3\ \mu\text{m} \times 3\ \mu\text{m}$ AFM topographic scans corresponding to the STA films shown in (a).
    (c) High-resolution XRD rocking curve ($\omega$-scan) of the STA (002) diffraction peak. The solid red line represents a Lorentzian line-shape fit, demonstrating a remarkably narrow FWHM of $0.08^\circ$.
    (d) Azimuthal $\phi$-scan patterns of the asymmetric (110) reflection for the STA thin film (top panel) and the underlying STO substrate (bottom panel), confirming the cube-on-cube in-plane epitaxial growth.(e) High-resolution reciprocal space map acquired in the vicinity of the (103) substrate and film peaks. A faint, elongated film peak along the $Q_z$ direction vertically aligned with the substrate peak confirms that the STA film is coherently strained.
    (f) The extracted rocking curve FWHM plotted as a function of STA film thickness. The consistently small FWHM values ($\sim 0.08^\circ$) across all thicknesses indicate the exceptionally high crystalline quality of the STA thin films.}
    \label{Fig1-XRD}
\end{figure*}
\subsection{Structral properties}
Stabilizing single-crystal perovskite $\text{SrTaO}_3$ phase is notoriously challenging; therefore, experimental reports on its single-crystal structure remain scarce. Previous structural studies indicate a cubic perovskite structure with lattice parameters $a = \SI{4.007}{\angstrom}$~\cite{ALI2015308}. In this work, epitaxial STA thin films ($d = 8.3\text{--}56.8\text{ nm}$) were grown on single-crystal STO substrates ($a_s = \SI{3.905}{\angstrom}$) using pulsed laser deposition. Because the in-plane lattice parameter of STO is smaller than that of bulk STA, the substrate imparts epitaxial compressive strain ($\epsilon = \frac{a_s - a}{a} \times 100 \approx -2.5\%$), resulting in an expanded out-of-plane lattice parameter. To optimize crystalline quality and electrical conductivity, we systematically varied the deposition temperature ($T_d = 600\text{--}750\,^\circ\text{C}$) and oxygen partial pressure ($p_{\text{O}_2} = 3 \times 10^{-5}$ to $3 \times 10^{-3}\text{ torr}$). The role of strain and symmetry evolution was subsequently investigated across a thickness series ($8.3\text{--}56.8\text{ nm}$). Film thicknesses were determined using XRR measurements and fitting. Figure~\ref{Fig1-XRD}(b) displays a representative XRR pattern, and the corresponding Kiessig fringe fit for a $\SI{11.4}{nm}$ thick STA film.

Figure~\ref{Fig1-XRD}(a) displays the out-of-plane X-ray diffraction $\theta\text{--}2\theta$ scan of a $\SI{41.2}{nm}$-thick STA film deposited at $T_d = \SI{750}{\degree\text{C}}$ and $p_{\text{O}_2} = 3 \times 10^{-5}\text{ torr}$. Only STA $(00l)$ reflections alongside the STO $(00l)$ substrate peaks are visible, confirming $c$-axis-oriented epitaxial growth without secondary impurity phases. The XRD scans for other growth conditions are provided in the Supplementary Material Section~\ref{xray}. The out-of-plane lattice parameter $c$, extracted from the STA $(002)$ peak, remains nearly invariant at $4.02\text{--}\SI{4.04}{\angstrom}$ across thicknesses from $\SI{8.3}{nm}$ to $\SI{56.8}{nm}$ [see Supplementary Fig.~\ref{FigS4-XRD-summary}(a)], indicating that the films remain fully strained below the critical thickness for relaxation $\sim\SI{80}{nm}$ as demonstrated in earlier studies~\cite{Okuma2024}. Furthermore, $c$ monotonically decreases as $p_{\text{O}_2}$ increases from $3 \times 10^{-5}$ to $3 \times 10^{-3}\text{ torr}$ [Fig.~\ref{FigS4-XRD-summary}(d)] or as $T_d$ decreases from $\SI{750}{\degree\text{C}}$ to $\SI{600}{\degree\text{C}}$ [Fig.~\ref{FigS4-XRD-summary}(b)], reflecting improved crystallinity and stoichiometry at higher deposition temperatures and reduced oxygen pressures.

For the $\SI{41.2}{nm}$ film shown in Fig.~\ref{Fig1-XRD}(a), the rocking curve of the $(002)$ reflection (Fig.~\ref{Fig1-XRD}(c)) exhibits an exceptionally narrow full width at half maximum (FWHM) of $0.08^\circ$, reflecting high crystalline quality and strong $c$-axis orientation comparable to best values in the literature~\cite{Okuma2024}. Furthermore, Fig.~\ref{Fig1-XRD}(f) summarizes the rocking curve FWHM across the full thickness range ($8.3\text{--}56.8\text{ nm}$). The consistently narrow FWHM across all thicknesses indicates a minimal degree of mosaic spread and dislocation density. In-plane epitaxial alignment was confirmed via asymmetric $(110)$ $\phi$-scans [Fig.~\ref{Fig1-XRD}(d)], which display fourfold symmetry identical to the STO substrate, ruling out in-plane rotational domains. Reciprocal space mapping (RSM) around the STO/STA $(103)$ reflection [Fig.~\ref{Fig1-XRD}(e)] reveals that the film and substrate share an identical in-plane wavevector component ($\bf{Q_x}$), verifying coherent strain. The extracted in-plane and out-of-plane lattice constants are $\SI{3.908}{\angstrom}$ and $\SI{4.046}{\angstrom}$, respectively.

Combined XRD, rocking curve, $\phi$-scan, and RSM measurements confirm the successful epitaxial growth of high-quality perovskite STA. Surface morphology examined via AFM and SEM reveals smooth, highly uniform films devoid of microstructural defects and pinholes, with homogeneous elemental distribution. The inset in the Fig.~\ref{Fig1-XRD}(b) depict AFM surface topography over $\SI{3}{\micro\meter} \times \SI{3}{\micro\meter}$ areas for films deposited at $T_d = \SI{750}{\degree\text{C}}$ ($p_{\text{O}_2} = 3 \times 10^{-5}$). The root-mean-square (rms) roughness (as shown in Fig.~\ref{FigS5-AFM-all}(d)) remains below $\SI{1}{nm}$ across all deposition temperatures and thicknesses, establishing smooth, uniform film growth.

\begin{figure*}[htb]
    \centering
    \includegraphics[width=0.9\linewidth]{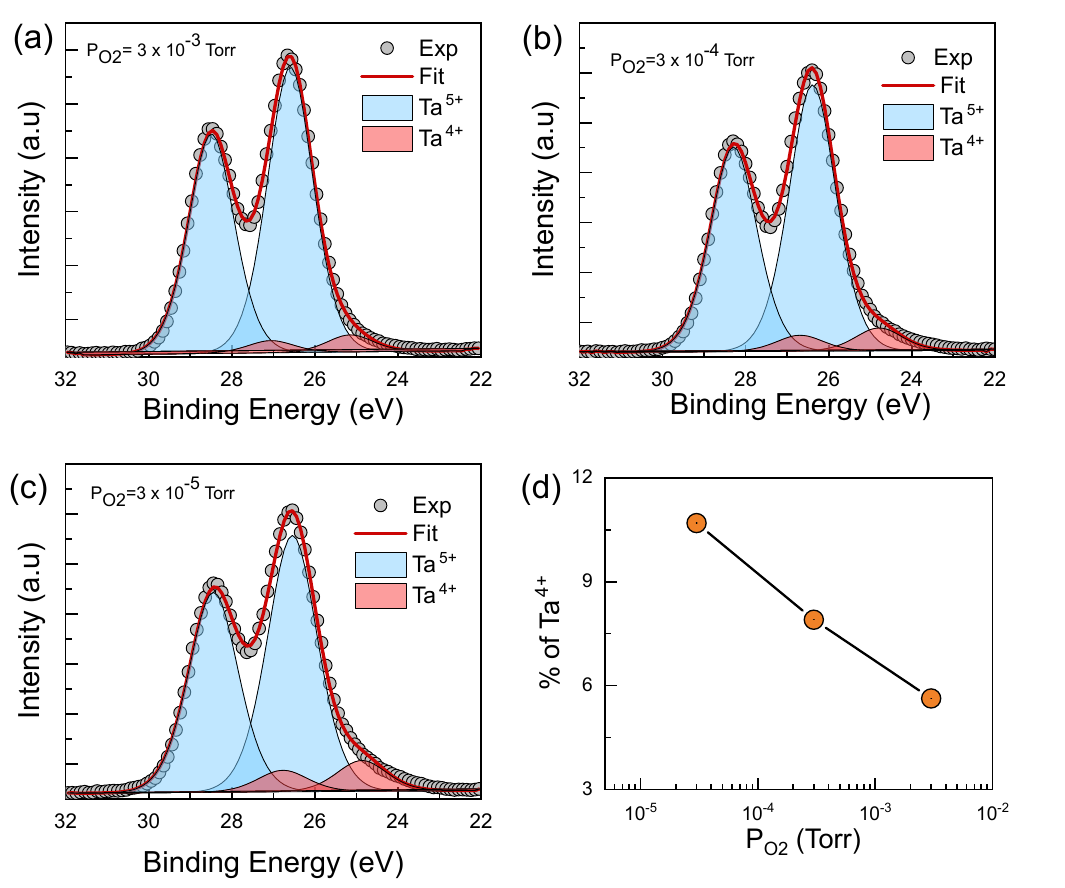}
    \caption{(a–c) X-ray photoelectron spectroscopy (XPS) spectra of the Ta $4f$ core levels for epitaxial STA thin films deposited at a constant substrate temperature of $T_{\text{d}} = 750\ ^\circ\text{C}$ under three varying oxygen partial pressures: (a) $p_{\text{O}_2} = 3 \times 10^{-3}\text{ torr}$, (b) $3 \times 10^{-4}\text{ torr}$, and (c) $3 \times 10^{-5}\text{ torr}$. The deconvolution of the Ta $4f$ core-level spectra into two distinct spin-orbit doublets confirms the coexistence of the $\text{Ta}^{4+}$ and $\text{Ta}^{5+}$ chemical states within the films.
    (d) The relative spectral fractional area of the $\text{Ta}^{4+}$ oxidation state, extracted from the core-level deconvolution, plotted as a function of the deposition oxygen partial pressure. The data demonstrate a clear monotonic increase in the metallic $\text{Ta}^{4+}$ valence state fraction as the oxygen partial pressure $p_{\text{O}_2}$ is systematically reduced during growth.}
    \label{fig2-xps}
\end{figure*}

The XPS measurements were performed at room temperature to determine the chemical composition and oxidation states of the STA thin films. Binding energies were calibrated using the adventitious carbon $\text{C } 1s$ peak at $\SI{284.8}{eV}$. Survey spectra (shown in the Supplementary Material Section~\ref{XPS}) confirm the presence of stoichiometric Sr, Ta, and O without extraneous secondary phases. High-resolution $\text{Ta } 4f$ core-level spectra for films deposited at a constant temperature ($T_d = \SI{750}{\degree\text{C}}$) under varying oxygen partial pressures ($p_{\text{O}_2} = 3 \times 10^{-3}$, $3 \times 10^{-4}$, and $3 \times 10^{-5}\text{ torr}$) are displayed in Figs.~\ref{fig2-xps}(a)\text{--}(c). The $\text{Sr } 3d$ and $\text{O } 1s$ core-level spectra are detailed in the Supplementary Material Section~\ref{XPS}. The $\text{Ta } 4f$ spectra were fitted using spin-orbit doublets with Lorentzian-asymmetric line shapes. The dominant spin-orbit doublet, positioned at binding energies of $\sim\SI{26.5}{eV}$ ($4f_{7/2}$) and $\sim\SI{28.4}{eV}$ ($4f_{5/2}$) with a spin-orbit splitting of $\sim\SI{1.9}{eV}$, corresponds to the pentavalent ($\text{Ta}^{5+}$) oxidation state. Deconvolution of the spectra necessitates two additional lower-binding-energy components ($\sim\SI{24.9}{eV}$ and $\sim\SI{26.8}{eV}$), indicating the coexistence of the tetravalent ($\text{Ta}^{4+}$) chemical state. During peak fitting, the FWHM was constrained to be identical for all components, and the integrated intensity ratio of the $4f_{7/2}$ and $4f_{5/2}$ peaks was fixed at $4:3$. Quantitative analysis reveals that the relative concentration of the $\text{Ta}^{4+}$ state reaches a maximum of $\sim 10.7\%$ for films deposited at $p_{\text{O}_2} = 3 \times 10^{-5}\text{ torr}$ and $T_d = \SI{750}{\degree\text{C}}$ [Fig.~\ref{fig2-xps}(c)]. This optimal growth condition shows the highest conductivity. As summarized in Fig.~\ref{fig2-xps}(d), the $\text{Ta}^{4+}$ fraction decreases monotonically with increasing oxygen partial pressure, demonstrating that $p_{\text{O}_2}$ effectively governs oxygen stoichiometry and valence oxidation. Because the fully oxidized $\text{Ta}^{5+}$ state ($5d^0$) yields insulating behavior as observed in compounds like $\text{Sr}_2\text{Ta}_2\text{O}_7$ ~\cite{Nanamatsu1975}, the introduction of $\text{Ta}^{4+}$ ($5d^1$) provides itinerant charge carriers via one-electron doping. Consequently, tuning the deposition oxygen pressure offers a precise method to control the $\text{Ta}^{4+}/\text{Ta}^{5+}$ ratio and modulate carrier density in STA thin films.

\subsection{Transport properties}

\begin{figure*}[htb]
    \centering
    \includegraphics[width=0.85\linewidth]{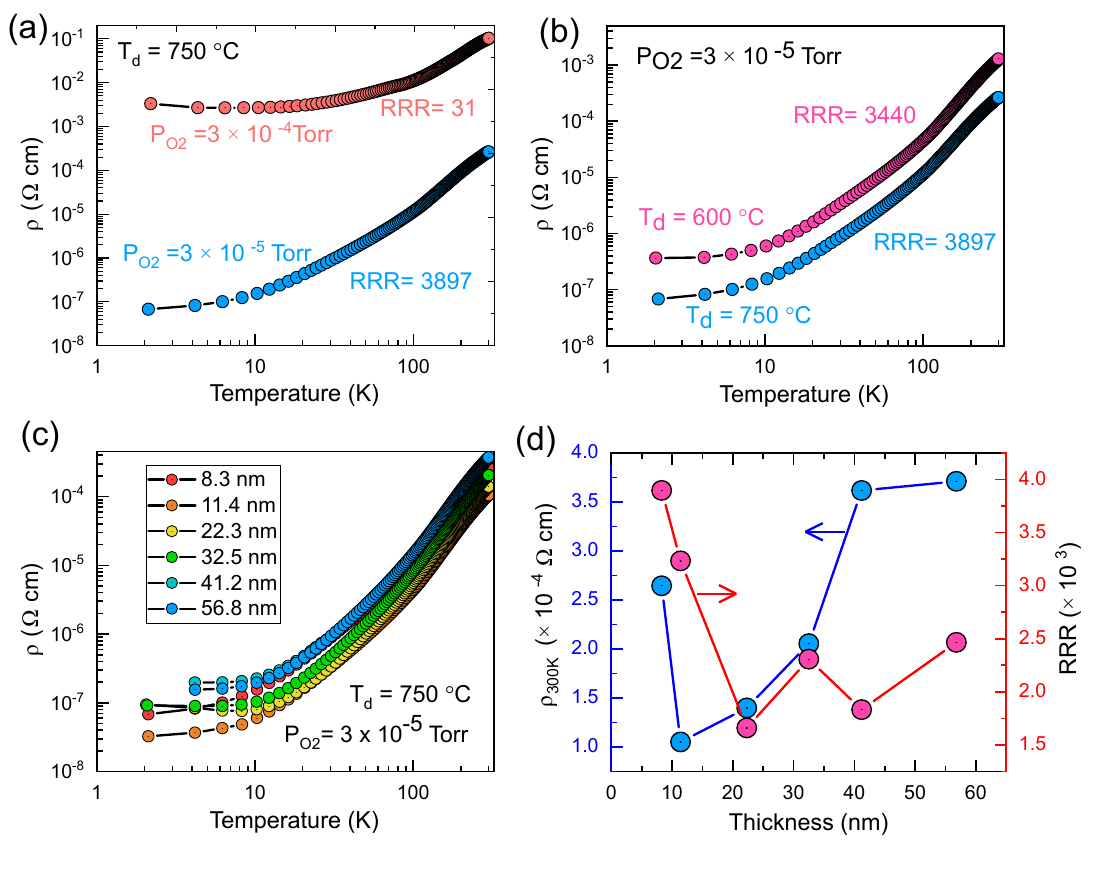}
    \caption{
    (a) Resistivity versus temperature for STA films deposited at two different oxygen partial pressures, $p_{\text{O}_2} = 3 \times 10^{-4}\text{ torr}$ and $3 \times 10^{-5}\text{ torr}$, while maintaining a constant deposition temperature of $T_{\text{d}} = 750\ ^\circ\text{C}$. A massive four-order-of-magnitude reduction in overall resistivity is observed when the growth oxygen pressure is reduced from the $10^{-4}\text{ torr}$ to the $10^{-5}\text{ torr}$ .(b) Temperature-dependent resistivity of STA films grown at the same oxygen partial pressure ($p_{\text{O}_2} = 3 \times 10^{-5}\text{ torr}$) but at two different deposition temperatures: $T_{\text{d}} = 600\ ^\circ\text{C}$ and $750\ ^\circ\text{C}$. 
    (c) Temperature dependence of resistivity for a thickness series of six STA thin films, ranging from $8.6\text{ nm}$ to $56.8\text{ nm}$. All films in this series were deposited under the optimized growth conditions of $T_{\text{d}} = 750\ ^\circ\text{C}$ and $p_{\text{O}_2} = 3 \times 10^{-5}\text{ torr}$.(d) Thickness dependence of the room-temperature resistivity ($\rho_{300\text{ K}}$, left axis) and the residual resistivity ratio (RRR, right axis), with both parameters extracted directly from the temperature-dependent resistivity data presented in panel (c).}
    \label{Fig3-RT-all}
\end{figure*}

As established in the preceding section, the ratio of $\text{Ta}^{4+}$ to $\text{Ta}^{5+}$ in epitaxial STA thin films is highly sensitive to the deposition oxygen partial pressure $p_{\text{O}_2}$. To elucidate how this growth-induced mixed-valency governs charge transport, we measured the temperature-dependent resistance of STA films synthesized across various $p_{\text{O}_2}$ values and substrate temperatures $T_d$. Figures~\ref{Fig3-RT-all}(a) and ~\ref{Fig3-RT-all}(b) illustrate the temperature-dependent resistivity ($\rho(T)$ from $2\text{ to }\SI{300}{K}$) for films deposited under two representative oxygen partial pressures (at a fixed $T_d = \SI{750}{\degree\text{C}}$) and deposition temperatures (at a fixed $p_{\text{O}_2}$), respectively. Across all synthesized STA films, resistivity decreases monotonically with decreasing temperature down to \SI{2}{K}, confirming metallic behavior ($\partial\rho/\partial T > 0$). As shown in Fig.~\ref{Fig3-RT-all}(a), reducing $p_{\text{O}_2}$ drives a massive five-order-of-magnitude reduction in overall resistivity, consistent with prior reports demonstrating that oxygen-rich growth leads to high-resistivity STA~\cite{Zhang-PRB-2023}. The residual resistivity ratio ($\text{RRR} = \rho_{\SI{300}{K}} / \rho_{\SI{2}{K}}$), which serves as a metric for crystalline defect concentration, increases by two orders of magnitude---from 31 to 3897---as $p_{\text{O}_2}$ is lowered. This extreme sensitivity to oxygen stoichiometry is similar to findings in the structural analog $4d$ sister compound $\text{SrNbO}_3$, where films transition from insulating to metallic as the growth oxygen pressure is reduced from $10^{-4}$ to $10^{-6}\text{ torr}$ \cite{DiPietro2022,Wan2017}.

Raising the deposition temperature from \SI{600}{\degree\text{C}} to \SI{750}{\degree\text{C}} [Fig.~\ref{Fig3-RT-all}(b)] also decreases overall resistivity, though the variation remains within the same order of magnitude and is far less dramatic than the effect of $p_{\text{O}_2}$. The corresponding RRR values remain comparable between \SI{600}{\degree\text{C}} ($\text{RRR} = 3440$) and \SI{750}{\degree\text{C}} ($\text{RRR} = 3897$). Optimizing both parameters yields the lowest overall resistivity and an exceptionally high RRR of $\sim 3897$ at $p_{\text{O}_2} = 3 \times 10^{-5}\text{ torr}$ and $T_d = \SI{750}{\degree\text{C}}$, comparable to values previously reported for high-quality STA thin films~\cite{Zhang2021}. We designate this particular growth parameter as the \textit{optimal deposition condition}. This metallic transport behavior correlates directly with our XPS results, confirming that films deposited at $p_{\text{O}_2} = 3 \times 10^{-5}\text{ torr}$ and $T_d = \SI{750}{\degree\text{C}}$ maximize the concentration of the metallic $\text{Ta}^{4+}$ state.

We further investigated the thickness dependence of transport properties for STA thin films ($8.3\text{--}\SI{56.8}{nm}$) grown under optimal conditions ($T_d = \SI{750}{\degree\text{C}}$, $p_{\text{O}_2} = 3 \times 10^{-5}\text{ torr}$), as summarized in Fig.~\ref{Fig3-RT-all}(c). The corresponding room-temperature resistivity and RRR values are compiled in Fig.~\ref{Fig3-RT-all}(d). Room-temperature resistivities ranged between $100\text{ and }\SI{400}{\micro\Omega\cdot cm}$, comparable to conventional spin Hall metals like Pt and consistent with related $4d/5d$ perovskites such as $\text{SrNbO}_3$ ($\sim 50\text{--}\SI{200}{\micro\Omega\cdot cm}$), $\text{SrVO}_3$ ($\sim\SI{50}{\micro\Omega\cdot cm}$), and the ultra-conductive $\text{SrMoO}_3$ ($\sim\SI{5.1}{\micro\Omega\cdot cm}$)~\cite{Rimal2026,Biswas2023}. Under optimal growth conditions, our STA/STO thin films achieve nominal low-temperature (\SI{2}{K}) resistivities four orders of magnitude smaller, reaching approximately $10^{-8}\ \Omega\cdot\text{cm}$, which matches the same order of magnitude previously reported for STA thin films~\cite{Zhang2021}. As displayed in Fig.~\ref{Fig3-RT-all}(d), the overall film resistivity decreases as the STA layer thickness is reduced from \SI{56.8}{nm} down to \SI{8.3}{nm}, while the RRR demonstrates a non-monotonic upward trend with decreasing thickness. This trend is highly counterintuitive because standard metallic thin films ordinarily exhibit increased resistivity as thickness is reduced due to enhanced boundary and surface scattering. This anomaly strongly suggests that electrical transport cannot be fully accounted for by intrinsic conduction through the bulk STA layer alone. Instead, parallel conduction channels---specifically the STO/STA interfacial 2DEG and an oxygen-deficient bulk STO substrate---must be taken into account. 
This is consistent with recent band alignment models predicting the formation of an ohmic junction at the STO/STA heterointerface~\cite{Zhang2021}.\\

The metallic temperature dependence of resistivity from $T = \SI{2}{K}$ to \SI{200}{K} across all investigated thicknesses follows the Fermi-liquid relation~\cite{Behnia2022,Abrikosov2017-bj,Landau:1956zuh}:
\begin{equation}
\rho(T) = \rho_0 + A T^2 + B T^3
\end{equation}
where $\rho_0$ represents the residual resistivity arising from structural disorder and impurities, $A$ is the coefficient quantifying electron-electron scattering (a hallmark of Fermi-liquid ground states), and the $B T^3$ term corresponds to electron-phonon scattering contributions. See Supplementary Material Section ~\ref{RT} for the Fermi-liquid model fits applied to STA thin films across the entire thickness range ($8.3\text{ to }\SI{56.8}{nm}$). The extracted values for residual resistivity $\rho_0$ (\SI{0.102}{\micro\Omega\cdot cm}) and the coefficients $A$ (\SI{5.54 e-6}{\micro\Omega\cdot cm\cdot K^{-2}}) and $B$ (\SI{5.54 e-8}{\micro\Omega\cdot cm\cdot K^{-3}}) are consistent with prior findings for related correlated oxides such as $\text{SrNbO}_3$~\cite{Oka2015}. Because the electron-phonon coefficient $B$ is found to be orders of magnitude smaller than the electron-electron coefficient $A$, the resistivity follows a dominant $T^2$ dependence. This confirms that low-temperature transport is primarily governed by electron-electron interactions, mirroring the established behavior of strongly correlated systems such as $\text{SrMoO}_3$, $\text{SrVO}_3$, and $\text{SrNbO}_3$~\cite{Coulter2026}. Additionally, plotting the resistivity curves on a log-log scale [Figs.~\ref{Fig3-RT-all}(a), (b), and (c)] confirms the complete absence of any low-temperature resistivity upturns across all the investigated STA thin films.\\

\begin{figure*}[htb]
    \centering
    \includegraphics[width=1.0\linewidth]{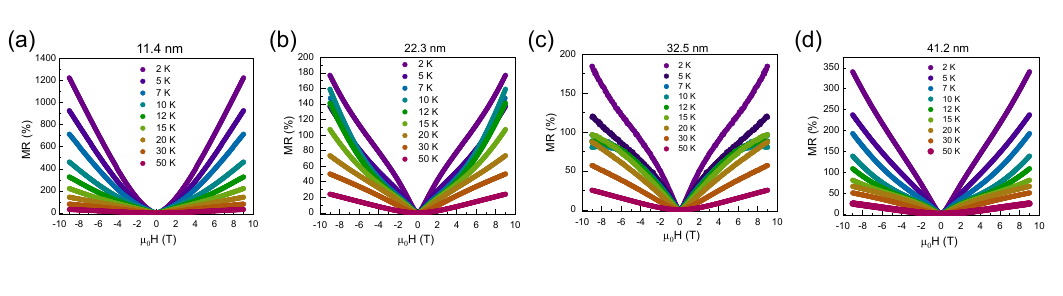}
    \caption{
    Isothermal magnetic field dependence of the magnetoresistance (MR) measured in the temperature range of $2\text{ to }50\text{ K}$ for epitaxial STA thin films of varying thicknesses: (a) $11.4\text{ nm}$, (b) $22.3\text{ nm}$, (c) $32.5\text{ nm}$, and (d) $41.2\text{ nm}$. For the ultrathin $11.4\text{-nm}$ film shown in (a), the positive MR reaches a maximum of approximately $1200\%$ at $2\text{ K}$, representing an order-of-magnitude enhancement compared to the MR magnitudes of the thicker STA films. Across all investigated film thicknesses, the overall MR remains strictly positive. Furthermore, at the lowest temperatures, a pronounced sharp dip in the MR profile emerges in the low-field regime. This distinct zero-field cusp signifies the presence of the WAL effect, driven by strong SOC within the system.}
    \label{Fig4-MR-all}
\end{figure*}

To elucidate the underlying electrical transport mechanisms, we performed systematic magnetoresistance (MR) and Hall effect measurements on epitaxial STA thin films of varying thicknesses grown under optimal condition. Figure~\ref{Fig4-MR-all} displays the magnetic field dependence of the magnetoresistance $\left(MR = \frac{\rho(B) - \rho(B=0\text{ T})}{\rho(B=0\text{ T})} \times 100\%\right)$ measured at various temperatures with the magnetic field applied perpendicular to the film surface ($B \perp \text{film}$). To rigorously isolate true MR effects from antisymmetric Hall voltage admixtures, all longitudinal resistivity traces were symmetrized using:
$
\rho_{xx}(B) = \frac{\rho_{xx}(B) + \rho_{xx}(-B)}{2}.
$
Across all investigated thicknesses, the STA films exhibit large positive MR exceeding 100\% when cooled down to the lowest measured temperature of 2~K. Quite remarkably, the thinnest 11.4-nm STA film [Fig.~\ref{Fig4-MR-all}(a)] displays an enormous, order-of-magnitude enhancement in MR—reaching up to 1200\% at 2~K under a maximum applied field of 9~T. This represents a tenfold increase compared to thicker films. This pronounced, thickness-dependent positive MR is consistent with values previously reported for high-purity STA and isostructural ($4d^1$ oxide films) SrNbO$_3$ thin films~\cite{Zhang2021-prb}.

At high temperatures ($T > 50\text{ K}$), the magnetoresistance exhibits a classical parabolic dependence on the magnetic field ($MR \propto B^2$), characteristic of Lorentz-force-driven orbital magnetoresistance as described by Kohler's rule, which yields a quadratic field dependence at low fields and a tendency toward saturation at high fields~\cite{Kohler1938}. As the temperature drops below 20~K, the overall MR magnitude rises significantly, and its low-field dependence shifts from parabolic to linear behavior, whereas the high-field regime remains parabolic [See Fig.~\ref{Fig4-MR-all}(a)-(d)].

Near zero magnetic field, a sharp linear dip emerges in the low-temperature MR, signaling the onset of the weak antilocalization (WAL) effect—a hallmark signature of quantum diffusive transport driven by strong SOC. The WAL effect originates from quantum interference between phase-coherent electrons traversing time-reversal loops. Depending on the accumulated phase shift around the time-reversal loop, quantum interference can induce either weak localization or weak antilocalization. Specifically, a non-trivial $\pi$ phase shift yields the destructive interference characteristic of weak antilocalization. An applied magnetic field suppresses these quantum conductance corrections, producing a sharp, V-shaped positive magnetoresistance cusp near zero field.

\begin{figure*}[htb]
    \centering
    \includegraphics[width=1.05\linewidth]{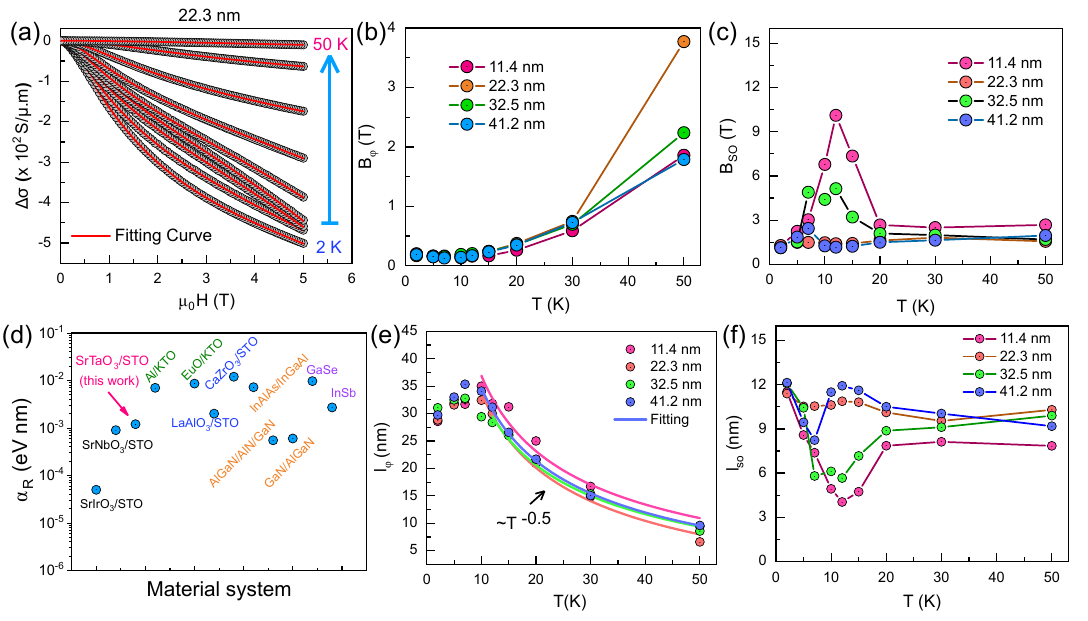}
    \caption{
    (a) Magnetic field dependence of the magnetoconductance change, $\Delta\sigma_{xx}(B)$, measured in the temperature range of $2\text{ to }50\text{ K}$. The solid red lines represent numerical fits to the experimental data using the HLN weak antilocalization model.
    (b) Temperature evolution of the characteristic phase-coherence field ($B_\phi$) extracted from the HLN fitting in (a) for STA thin films of varying thicknesses ($d = 11.4, 22.3, 32.5$, and $41.2\text{ nm}$).
    (c) Corresponding temperature dependence of the characteristic spin-orbit field, $B_{\text{SO}}$ ,for the same STA thickness series, as extracted from the HLN fitting.
    (d) A comparative benchmarking of the Rashba parameter ($\alpha_{\text{R}}$) across various prototypical oxide heterostructures, demonstrating that the STA thin films host one of the largest interfacial Rashba spin-orbit coupling values reported among oxide interfaces to date~\cite{Zhang2014,Okuma2024,VicenteArche2021,Kumar2020,Singh2017,Kwon2023,Nitta1997,Kurdak2006,Schmult2006,Takasuna2017,Lei2022}.
    (e) Extracted temperature dependence of the phase-coherence length ($l_\phi$) for the various film thicknesses, calculated directly from the dephasing fields presented in (b).
    (f) Temperature dependence of the spin-orbit relaxation length ($l_{\text{so}}$) for the corresponding thicknesses, calculated from the spin-orbit fields presented in (c).
    }
    \label{Fig5-WAL-Fit}
\end{figure*}

To quantitatively extract the WAL parameters, we evaluated the magnetoconductance change $\Delta\sigma_{xx}(B) = \sigma_{xx}(B) - \sigma_{xx}(0)$, where:
$
\sigma_{xx}(B) = \frac{\rho_{xx}}{\rho_{xx}^2 + \rho_{yx}^2} 
$
is derived from the measured longitudinal ($\rho_{xx}$) and Hall resistivities ($\rho_{yx}$). Figure ~\ref{Fig5-WAL-Fit}(a) illustrates the field-dependent magnetoconductance for a 22.3 nm thick STA film, with analogous analyses for other film thicknesses provided in the supplementary material section~\ref{WAL}.

To analyze the magnetoconductance (MC) data, we employed the well-established Hikami-Larkin-Nagaoka (HLN) model, according to which the quantum correction arising from weak antilocalization is expressed as~\cite{Hikami1980}:

\begin{widetext}

\begin{align}
\Delta\sigma_{xx} &= -\alpha \frac{e^2}{\pi h} \Bigg[ \frac{1}{2}\Psi\left(\frac{1}{2} + \frac{B_{\phi}}{B}\right) - \frac{1}{2}\ln\left(\frac{B_{\phi}}{B}\right) - \Psi\left(\frac{1}{2} + \frac{B_{\phi} + B_{so}}{B}\right) + \ln\left(\frac{B_{\phi} + B_{so}}{B}\right) \nonumber \\
&\quad - \frac{1}{2}\Psi\left(\frac{1}{2} + \frac{B_{\phi} + 2B_{so}}{B}\right) + \frac{1}{2}\ln\left(\frac{B_{\phi} + 2B_{so}}{B}\right) \Bigg] - DB^2
\end{align}
\end{widetext}
where $\Psi$ denotes the digamma function, and $B_{so} = \frac{\hbar}{4e l_{SO}^2}$ and $B_{\phi} = \frac{\hbar}{4e l_{\phi}^2}$ represent the characteristic spin-orbit and phase-coherence (dephasing) fields, respectively. The prefactor $\alpha$ corresponds to the contribution per conduction channel in two-dimensional systems ($\alpha = -1$ for WAL). Although the HLN formulation was originally derived for a strict 2D system, it is routinely adapted to 3D systems, with an enlarged effective $\alpha$ parameter. We estimated $\alpha$ ($\sim 10^6$) to be a large magnitude commonly observed in multi-channel 3D conductors due to the contributions of numerous parallel conduction channels. To account for classical orbital magnetoresistance originating from the Lorentz force, the final quadratic term ($DB^2$) is incorporated into the expression, effectively capturing the behavior described by Kohler's rule. The complete expression accurately fits the experimental MC data at all temperatures below 50~K, as highlighted in Fig.~\ref{Fig5-WAL-Fit}(a).

The extracted characteristic fields $B_{\phi}$ and $B_{SO}$ are plotted as a function of temperature in Figs.~\ref{Fig5-WAL-Fit}(b) and (c). The observed values—ranging from $B_{SO} \sim 1\text{--}10\text{ T}$ and $B_{\phi} \sim 0.1\text{--}4\text{ T}$—are comparable to those reported for the benchmark LAO/STO interfacial 2DEG systems ($0.1\text{ T} < B_{SO} < 10\text{ T}$ and $0.05\text{ T} < B_{\phi} < 2\text{ T}$ at 1.5~K)~\cite{Hurand2015,Caviglia2010,Lin2019}. Below 50~K, $B_{SO}$ significantly exceeds $B_{\phi}$, indicating that spin-orbit scattering dominates the overall relaxation rate in this regime.

The dephasing field $B_{\phi}$ exhibits a pronounced temperature dependence, increasing monotonically with temperature as expected from the thermally activated increase of inelastic scattering rates. Conversely, the characteristic spin-orbit field $B_{SO}$ remains roughly temperature-independent, apart from an anomalous rise near 10~K. This temperature-independent behavior of $B_{SO}$ is consistent with systems characterized by strong SOC and other oxide interface heterostructures~\cite{Hurand2015}.

To quantify the underlying quantum transport length scales, we estimated the phase-coherence length ($l_{\phi}$) and spin-orbit relaxation length ($l_{so}$) from the respective characteristic fields using the relation $B_{\phi,so} = \frac{\hbar}{4e l_{\phi,so}^2}$, where $l_{\phi,so} = \sqrt{D\tau_{\phi,so}}$ incorporates the diffusion coefficient $D$ and scattering times $\tau$. 
At $T = 10\text{ K}$, the extracted phase coherence length reaches $l_{\phi} \sim 35\text{ nm}$—comparable to the $\sim 22\text{-nm}$ film thickness—before declining sharply to $\sim 10\text{ nm}$ at 50~K. This thermal reduction is expected, as $l_{\phi}$ characterizes the phase relaxation length of electronic states, which is suppressed by phase-decoherence mechanisms such as inelastic scattering ($e$-$e$ and $e$-$ph$ interactions) and spin-flip scattering. Furthermore, because $l_{\phi}$ estimates the concentration of phase-shifting scattering centers, it serves as a sensitive probe of overall crystalline and electronic perfection. The observation that $l_{\phi}$ exceeds the physical thickness of the STA film confirms the exceptional structural and electronic quality of our epitaxial films.
Above $10\text{ K}$, the phase coherence length ($l_\phi$) exhibits a power-law temperature dependence, $l_\phi \propto T^{-p}$, with an extracted exponent of $p = 1/2$ [see Fig.~\ref{Fig5-WAL-Fit}(e)]. This scaling indicates that electron-electron ($e\text{--}e$) scattering, rather than electron-phonon ($e\text{--}\text{ph}$) scattering, is the dominant dephasing mechanism in this temperature regime~\cite{Lee1985}.

Figure~\ref{Fig5-WAL-Fit}(f) summarizes the temperature evolution of the spin-orbit length $l_{so}$. The spin-orbit length defines the spatial scale over which an electron spin decoheres due to spin-orbit interactions. Consistent with systems exhibiting strong SOC, $l_{so}$ was found to be substantially shorter than the phase coherence length $l_{\phi}$ at temperatures below 50~K. Using the extracted spin-orbit length, we estimated the Rashba coupling parameter ($\alpha_R$) via the relation:
$
\alpha_R = \frac{\hbar^2}{2m l_{SO}}
$
The calculated value is $\alpha_R = 1.2 \times 10^{-12}\text{ eV}\cdot\text{m}$, which is comparable to the $\alpha_R = 1.0 \times 10^{-12}\text{ eV}\cdot\text{m}$ reported for epitaxial films of the isostructural oxide SrNbO$_3$~\cite{Okuma2024,Okuma2024-prb}. A comparison of Rashba parameters across various oxide heterostructures is presented in Fig.~\ref{Fig5-WAL-Fit}(d), establishing that STA thin films host one of the largest $\alpha_R$ values observed among oxide interfaces to date.\\

\begin{figure*}[htb]
    \centering
    \includegraphics[width=0.85\linewidth]{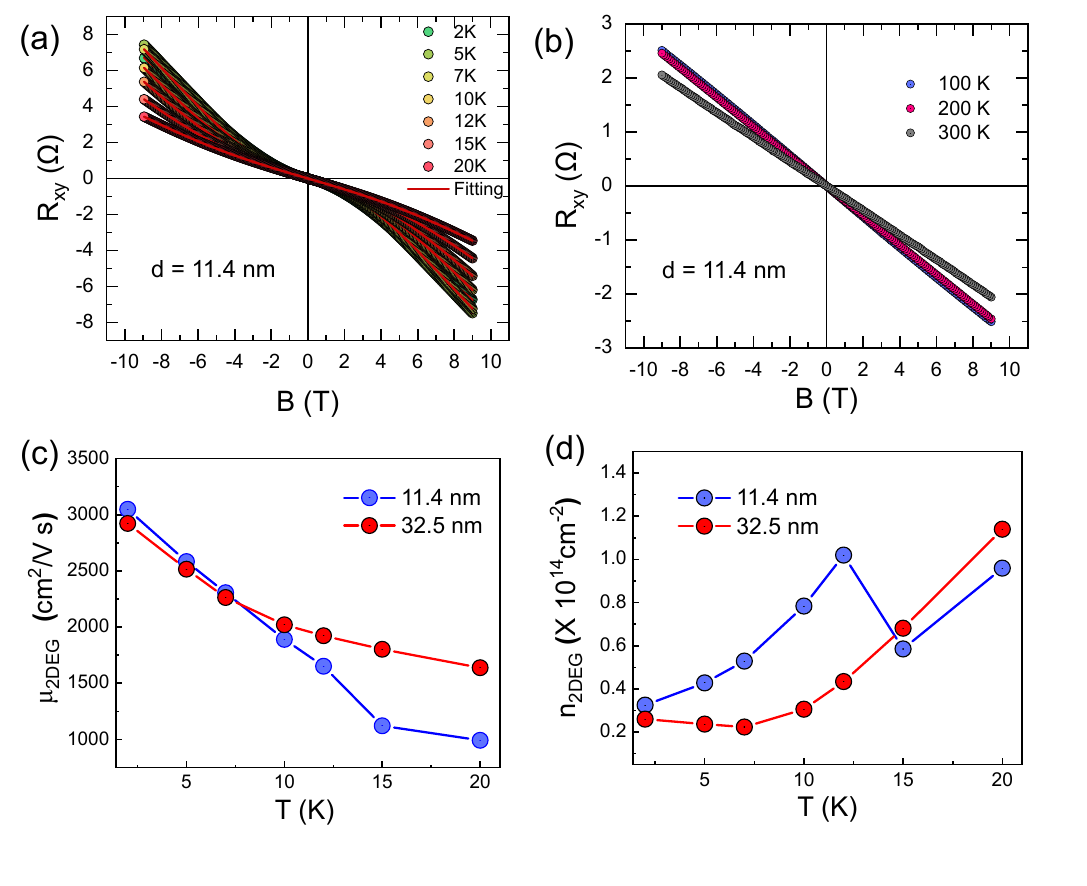}
    \caption{
    (a) Magnetic field dependence of the antisymmetrized transverse Hall resistance ($R_{xy}$) measured between $T = 2\text{ K}$ and $20\text{ K}$ for an $11.4\text{-nm}$-thick epitaxial STA thin film. The pronounced low-field nonlinearity indicates multi-channel conduction. The solid red lines represent numerical fits to the experimental data utilizing a three-carrier model (Eq. 3 of the main text), which accounts for parallel transport through the intrinsic bulk STA layer, the high-mobility STA/STO interfacial 2DEG, and the oxygen-deficient STO substrate.
    (b) Magnetic field dependence of the Hall resistance measured at high temperatures ($T = 100$, $200$, and $300\text{ K}$). The linear field dependence with a negative slope confirms that single-band, electron-like charge carriers dominate transport in this high-temperature regime.
    (c) Temperature dependence of the STA/STO interfacial 2DEG mobility extracted from the low-temperature fits. The mobility rises monotonically with cooling, reaching a maximum value of $\sim 3000\text{ cm}^2\text{V}^{-1}\text{s}^{-1}$ at the lowest temperatures.(d) Temperature evolution of the interfacial 2DEG sheet carrier density $n_{2DEG}$in the $2\text{--}20\text{ K}$ range, exhibiting characteristic metallic behavior with a magnitude on the order of $\sim 10^{14}\text{ cm}^{-2}$.}
    \label{Fig6-Hall}
\end{figure*}

To understand the charge-carrier dynamics governing electrical transport, we measured the transverse Hall resistance of the STA thin films as a function of both temperature and thickness. 
To eliminate any symmetric longitudinal magnetoresistance contributions from the Hall signal, the raw data were antisymmetrized using the standard relation:
$
R_{xy} = \frac{R_{xy}(+B) - R_{xy}(-B)}{2}.
$
The resulting antisymmetrized Hall resistance as a function of the applied magnetic field ($B$) is presented in Fig.~\ref{Fig6-Hall}(b) for the thinnest 11-nm STA film at high temperatures (100, 200, and 300~K). 
Corresponding data for other film thicknesses are provided in Supplementary Material Section~\ref{Hall highT}.
At these high temperatures, the Hall resistance displays a perfectly linear dependence on the magnetic field with a negative slope.
This confirms that transport is predominantly governed by electron-type charge carriers, characteristic of a conventional metal with a single carrier species.

Assuming a single-band metallic model, we extracted the carrier density ($n$) and mobility ($\mu$) from the linear Hall regime using the relations:
$
n = \frac{1}{|e|} \left( \frac{dB}{d\rho_{xy}} \right) \quad \text{and} \quad \mu = \frac{1}{|e| \rho_{xx} n}
$
respectively. 
The extracted carrier density (Supplementary Fig.~\ref{fig-highT-Hall}(c)) is roughly temperature-independent at $n \approx 2 \times 10^{21}\text{ cm}^{-3}$.
This experimental value is consistent with previously reported values for STA/STO heterostructures and is in reasonable agreement with the theoretical limit of $n_{\text{theory}} \approx 1.55 \times 10^{22}\text{ cm}^{-3}$, which is expected for the $5d^1$ electronic configuration (one free electron per unit cell) of bulk STA~\cite{Zhang-PRB-2023,Zhang2021-smallSc}. 

For the 11-nm film, the room-temperature mobility is approximately $\mu~\approx25\text{ cm}^2\,\text{V}^{-1}\text{s}^{-1}$ and increases monotonically upon cooling [Fig.~\ref{fig-highT-Hall}(b)]---a trend successfully replicated across all measured STA thicknesses. 
Based on these high-temperature transport characteristics, we deduce that conduction is overwhelmingly dominated by the intrinsic bulk STA layer, with parallel conduction channels such as the STA/STO interfacial 2DEG and the oxygen-deficient STO substrate playing a negligible role in this high temperature regime.\\

At low temperatures, however, the transverse Hall resistance $R_{xy}(B)$ deviates from linearity, exhibiting a pronounced nonlinearity in the low-field regime before crossing over to a linear field dependence at high magnetic fields, as illustrated in Fig.~\ref{Fig6-Hall}(a).
The emergence of this non-linear Hall response provides clear evidence for multi-channel conduction involving coexisting hole- and electron-like charge carriers.
To quantify the respective carrier densities and mobilities of these parallel transport channels, we fitted the experimental $R_{xy}(B)$ curves using a three-carrier model~\cite{Zhang2021-smallSc,Vurgaftman1998,Dill2025}:

\begin{widetext}
\begin{equation}
R_{xy}(B) = \frac{\sigma_{xy}(B)}{\sigma_{xx}^2(B) + \sigma_{xy}^2(B)}.
~\label{3band}
\end{equation}

Where the conductivity tensor components are given by;

\begin{equation}
\sigma _{xx}(B)=\sum _{i=1}^{3}\frac{en_{i}\mu _{i}}{1+(\mu _{i}B)^{2}},\qquad \sigma _{xy}(B)=\sum _{i=1}^{3}s_{i}\frac{en_{i}\mu _{i}^{2}B}{1+(\mu _{i}B)^{2}}
~\label{multichannel}
\end{equation}
\end{widetext}

Here, $n_i$ and $\mu_i$ ($i = \text{(1) 2DEG, (2) STO, (3) STA}$) denote the carrier concentration and mobility of each conduction channel, respectively. The sign factor $s_i$ takes the value $-1$ for electrons and $+1$ for holes, following the standard convention in which an electron-dominated Hall slope is negative. To fit the experimental $R_{xy}$ data, we set $s_{\text{2DEG}} = +1$ to represent hole-like transport at the interface, and $s_{\text{STA}} = s_{\text{STO}} = -1$ to account for electron-like transport through the bulk STA film and the oxygen-deficient STO substrate, respectively.
Because this three-carrier formulation (Eq.~\ref{multichannel}) contains six independent fitting parameters, we constrained three variables---$n_{\text{STA}}$, $\mu_{\text{STA}}$, and $\mu_{\text{STO}}$---to ensure a unique and physically meaningful convergence.
Specifically, $n_{\text{STA}}$ and $\mu_{\text{STA}}$ were fixed to the values extracted from our room-temperature Hall measurements (see Supplementary Material Section~\ref{Hall highT}), where conduction occurs predominantly through the bulk STA layer. 
Additionally, the low-temperature STO substrate mobility was fixed at $\mu_{\text{STO}} \approx 1000\text{ cm}^2\,\text{V}^{-1}\text{s}^{-1}$, consistent with established literature values for oxygen-deficient STO~\cite{Reagor2005,Zhang2021-smallSc}. 

As shown in Fig.~\ref{Fig6-Hall}(a), Eq.~\ref{3band} reproduces the experimental Hall data with high accuracy.
The fitting yields an estimated substrate carrier concentration of $n_{\text{STO}} \approx 10^{16}\text{ cm}^{-3}$, which matches with values reported for oxygen-deficient STO in prior literature ($10^{16}-10^{20}\text{ cm}^{-3}$)~\cite{Spinelli2010,Zhang2021-smallSc,SantanderSyro2011}. 
The extracted temperature dependences of the interfacial carrier density ($n_{\text{2DEG}}$) and mobility ($\mu_{\text{2DEG}}$) for two representative film thicknesses are plotted in Figs.~\ref{Fig6-Hall}(c) and ~\ref{Fig6-Hall}(d), respectively. In the 2--20~K range, $n_{\text{2DEG}}$ remains nearly temperature-independent, showing only a slight decrease with cooling as expected for a metallic channel.
Simultaneously, the interfacial mobility increases rapidly with decreasing temperature, reaching a maximum value of $\mu_{\text{2DEG}} \approx 3000\text{ cm}^2\,\text{V}^{-1}\text{s}^{-1}$ at 2~K for the 32.5-nm STA film. 
This high mobility is consistent with previous reports on epitaxial STA thin films and is comparable to values observed in other 5d TMOs~\cite{Fujioka2019,Zhang-PRB-2023}. 
Furthermore, similar to isostructural $\text{SrNbO}_3$, this interfacial mobility is an order of magnitude higher than that of conventional oxide 2DEGs such as the $\text{LaAlO}_3/\text{SrTiO}_3$ (LAO/STO) heterointerface~\cite{Ohtomo2004-LAO-STO,Okuma2024,Ok2021}.

\section{Conclusions}

In summary, we have systematically investigated the structural, chemical, and magnetotransport properties of high-quality epitaxial STA thin films grown on STO substrates. Structural characterization confirms that the STA films are coherently strained with exceptionally smooth, sub-nanometer surface morphologies. Chemical analysis via XPS reveals the coexistence of $\text{Ta}^{4+}$ and $\text{Ta}^{5+}$ valence states, with the metallic $\text{Ta}^{4+}$ fraction scaling with oxygen deficiency during growth. 
By systematically tuning the oxygen stoichiometry and film thickness, we stabilized a coherently strained STA thin film that shows a giant, thickness-dependent positive magnetoresistance, reaching up to $1200\%$ at $2\text{ K}$ for ultrathin ($11.4\text{ nm}$) films at low temperature.
Detailed analysis of the non-linear Hall effect at low temperatures required a three-carrier transport model, revealing that conduction is governed by parallel contributions from the bulk STA film, the oxygen-deficient STO substrate, and an emergent hole-like 2DEG at the STA/STO interface.
Strikingly, this interfacial hole-like interfacial 2DEG channel exhibits a highly enhanced carrier mobility reaching $\sim 3000\text{ cm}^2\text{V}^{-1}\text{s}^{-1}$ at $2\text{ K}$ —an order of magnitude higher than canonical oxide interfaces such as LAO/STO.
Furthermore, low-field magnetoresistance measurements revealed a pronounced weak antilocalization effect. Modelling this quantum interference effect via the Hikami-Larkin-Nagaoka model allowed us to extract a giant interfacial Rashba spin-orbit coupling parameter of $\alpha_{\text{R}} \approx 1.2 \times 10^{-12}\text{ eV}\cdot\text{m}$ .By simultaneously hosting ultra-high carrier mobility and exceptionally strong spin-orbit coupling, the STA/STO heterointerface presents a highly promising platform for the realization of advanced oxide spin-orbitronic devices.

\section*{Data availability}
The data that support the findings of this study are available from the corresponding author upon reasonable request.

\section*{Conflicts of interest}
There are no conflicts to declare.
\section*{Acknowledgements}
PKM acknowledges funding from IIT Madras (Grants No. RF25260648PHRFER008989).

YKA acknowledges funding from the Prime Minister Research Fellowship (PMRF) Scheme grant No.SB23242097PHPMRF008140.

The authors acknowledge the Institute of Eminence (IoE) initiative scheme by the Indian Institute of Technology, Madras, for the financial and logistical support of the FORG.

The authors acknowledge the DST-FIST funding (Project No. SR/FST/PSII-038/2016) for the PPMS facility in the Department of Physics, IIT Madras, India.

The authors gratefully acknowledge Prof. B. R. K. Nanda and Prof. Debakanta Samal for insightful discussions.

\bibliography{reference}
\clearpage \newpage

\beginsupplement
\title{\papertitle\linebreak Supplementary  Material}
\maketitle
\begin{widetext}

\section{Solid-State Synthesis and Structural Verification of the $\text{Sr}_2\text{Ta}_2\text{O}_7$ Target}\label{PLD target}

To fabricate the epitaxial thin films investigated in this work, a polycrystalline $\text{Sr}_2\text{Ta}_2\text{O}_7$ ablation target was prepared via a conventional solid-state reaction method. High-purity starting precursors of $\text{SrCO}_3$ and $\text{Ta}_2\text{O}_5$ were weighed in an exact stoichiometric ratio, homogeneously mixed for $3\text{ hours}$, and subjected to an initial calcination step at $1000\ ^\circ\text{C}$ for $12\text{ hours}$. The resulting calcined powder was subsequently reground to ensure uniformity, compacted into a pellet, and sintered at $1100\ ^\circ\text{C}$ for $12\text{ hours}$ to form the dense $\text{Sr}_2\text{Ta}_2\text{O}_7$ target. To verify the phase purity and crystallographic formation of the synthesized material, powder X-ray diffraction (XRD) measurements were performed on a PANalytical Aeris diffractometer using $\text{Cu K}\alpha$ radiation ($\lambda = 1.54\ \text{\AA}$), with the corresponding diffraction pattern shown in Fig. S1.
\begin{figure}[htb]
    \centering
    \includegraphics[width=0.8\linewidth]{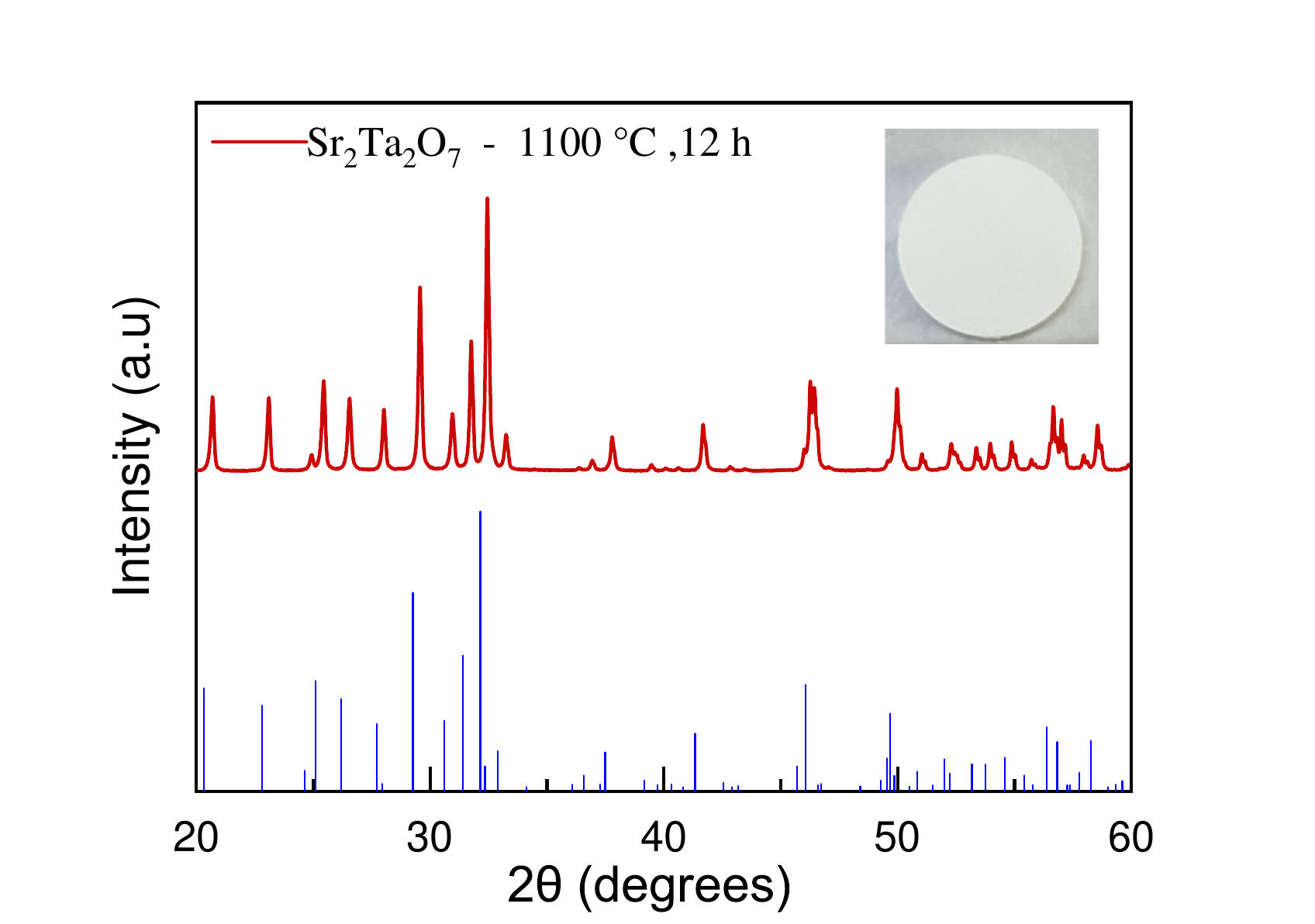}
    \caption{Powder X-ray diffraction (XRD) pattern of the polycrystalline $\text{Sr}_2\text{Ta}_2\text{O}_7$ target (top panel) compared with the  reference XRD pattern of $\text{Sr}_2\text{Ta}_2\text{O}_7$ (bottom panel), confirming phase purity. The inset shows a photograph of the $25\text{-mm}$ pulsed laser deposition (PLD) target used in this work.}
    \label{Target XRD}
\end{figure}
\newpage
\section{Substrate treatment for $\mathrm{TiO_2}$ termination}\label{TiO2 term}

Prior to deposition, the as-purchased STO substrates were treated to achieve an atomically flat, TiO$_2$-terminated surface. The substrates were first sequentially ultrasonicated in acetone, ethanol, and deionized (DI) water remove residual organic contaminants. Following this initial cleaning step, the STO was thermally annealed at 925 °C for 2 hours to promote surface reconstruction and the formation of a distinct step-terrace morphology. Finally, the substrates were etched in hot DI water at 70 °C to selectively dissolve the SrO surface species, yielding a pristine, single-terminated template suitable for subsequent high-quality epitaxial growth.
\begin{figure}[htb]
    \centering
    \includegraphics[width=1.0\linewidth]{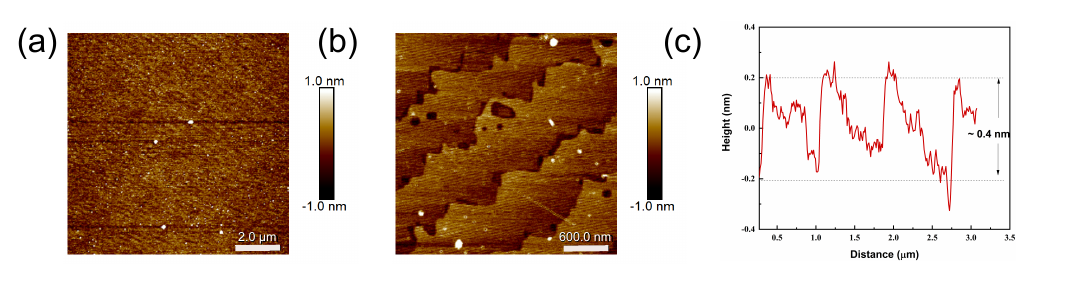}
    \caption{(a) AFM topography image of the as-received STO substrate. (b) AFM image of the TiO$_2$-terminated STO substrate following hot water etching, revealing well-defined atomic terraces. (c) Corresponding line-scan height profile across a 3.5 µm length, showing a terrace step height of ~0.4 nm, which is consistent with the single-unit-cell lattice parameter of STO (0.395 nm).}
    \label{FigS2-substrate}
\end{figure}

\newpage    
\section{Structural evolution of epitaxial $\text{SrTaO}_3$ (STA) thin films characterized via  X-ray diffraction (XRD) method.}\label{xray}
\begin{figure*}[htb]
    \centering
    \includegraphics[width=1.0\linewidth]{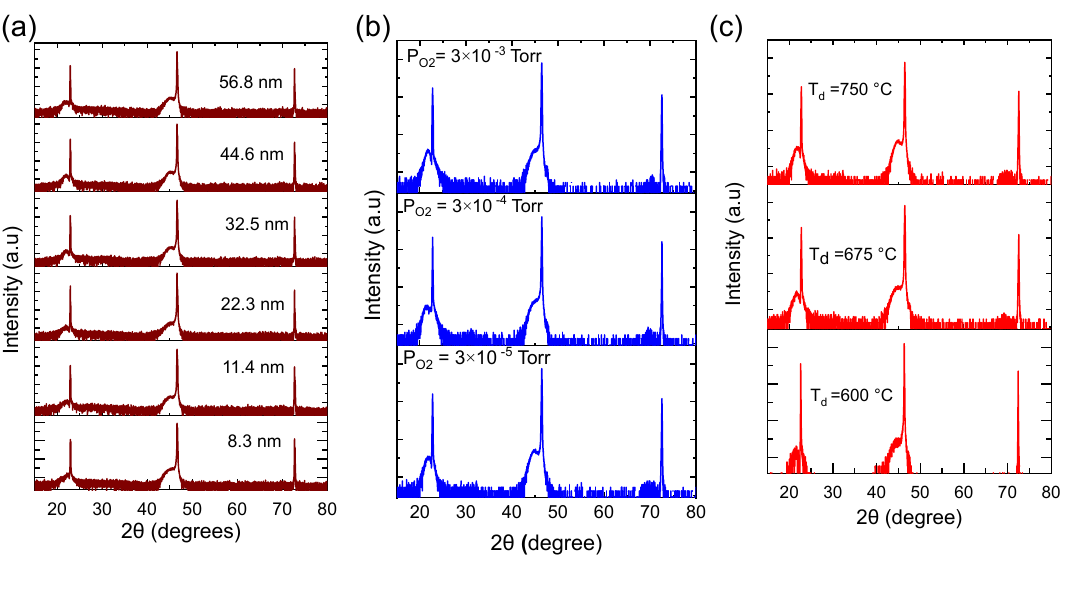}
    \caption{(a) $\theta\text{--}2\theta$ XRD scans of STA thin films with thicknesses ranging from $8.3\text{ nm}$ to $56.8\text{ nm}$, synthesized under optimal deposition parameters ($T_{\text{d}} = 750\ ^\circ\text{C}$, $p_{\text{O}_2} = 3 \times 10^{-5}\text{ torr}$). (b) $\theta\text{--}2\theta$ XRD profiles for STA films deposited at a fixed temperature ($T_{\text{d}} = 750\ ^\circ\text{C}$) across different oxygen partial pressures ($p_{\text{O}_2}$). (c) $\theta\text{--}2\theta$ XRD profiles for STA films grown at varying deposition temperatures ($T_{\text{d}}$) while keeping the oxygen partial pressure constant at $p_{\text{O}_2} = 3 \times 10^{-5}\text{ torr}$.}
    \label{FigS3-XRDall}
\end{figure*}

\begin{figure*}[htb]
    \centering
    \includegraphics[width=0.8\linewidth]{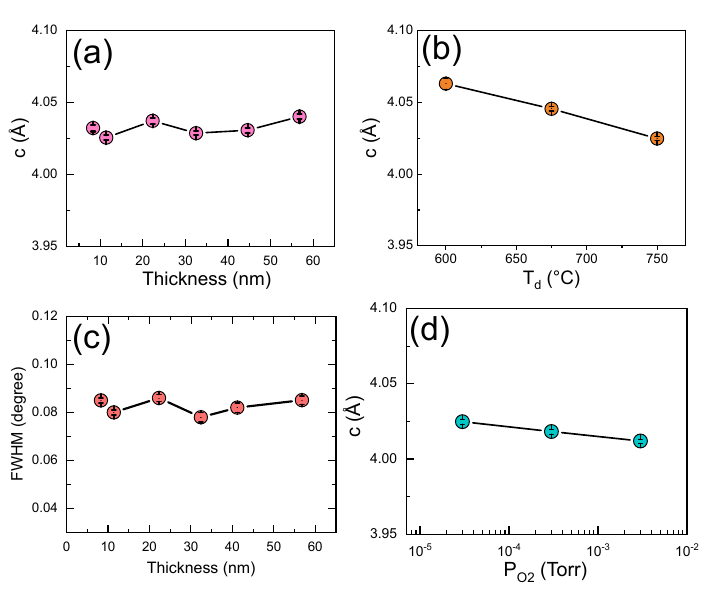}
    \caption{(a) Thickness dependence of the out-of-plane lattice parameter $c$, extracted from the STA (002) Bragg reflection in the $\theta-2\theta$ X-ray diffraction scans. The lattice parameter $c$ is nearly independent of film thickness across the investigated range ($8.6\text{ to }56.2\text{ nm}$), suggesting that the films remain fully strained to the substrate without macroscopic relaxation.
    (b) The out-of-plane lattice parameter plotted as a function of the deposition temperature. A slight monotonic decrease in the $c$-axis parameter is observed as the deposition temperature increases.
    (c) The extracted rocking curve full-width at half-maximum (FWHM) plotted as a function of STA film thickness. The consistently narrow FWHM values ($\sim 0.08^\circ$) across all thicknesses indicate the exceptionally high crystalline quality of the STA thin films. 
    (d) The dependence of the out-of-plane lattice parameter $c$ on the deposition oxygen partial pressure.    
}
    \label{FigS4-XRD-summary}
\end{figure*}

\begin{figure}[htb]
    \centering
    \includegraphics[width=0.8\linewidth]{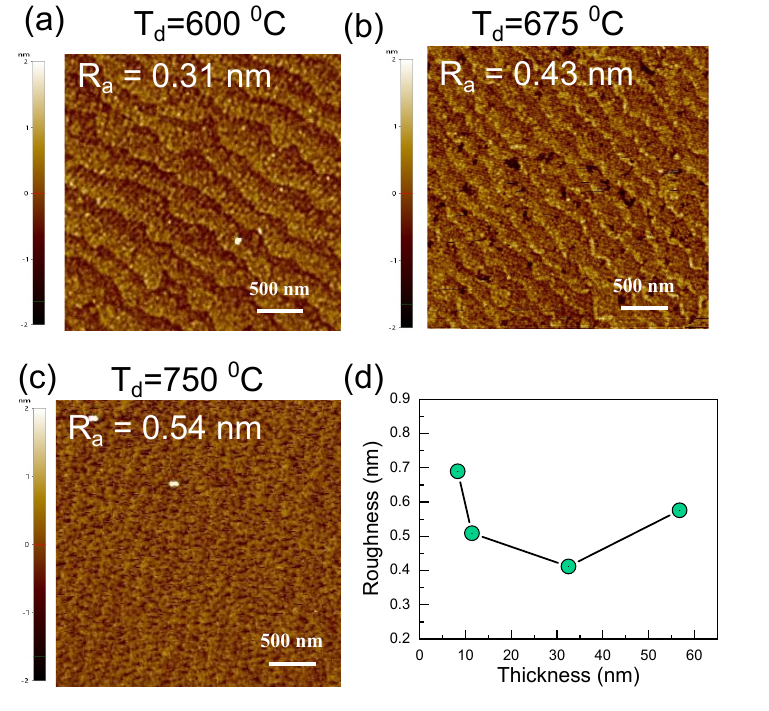}
    \caption{Surface morphology characterization of epitaxial $\text{SrTaO}_3$ (STA) thin films. (a–c) Atomic force microscopy (AFM) topographic scans over a $3\ \mu\text{m} \times 3\ \mu\text{m}$ area for STA films deposited at (a) $600\ ^\circ\text{C}$, (b) $675\ ^\circ\text{C}$, and (c) $750\ ^\circ\text{C}$. The indicated root-mean-square (RMS) roughness ($R_q$) remains below $1\text{ nm}$ in all cases, confirming highly smooth surface morphologies, while exhibiting a monotonic increase as the deposition temperature ($T_{\text{d}}$) is raised. (d) RMS roughness as a function of STA film thickness, showing that sub-nanometer surface roughness is maintained across the entire thickness series.}
    \label{FigS5-AFM-all}
\end{figure}

\clearpage

\section{X-ray photoelectron spectroscopy (XPS) chemical analysis of an epitaxial STA thin film}\label{XPS}

\begin{figure}[htb]
    \centering
    \includegraphics[width=1.0\linewidth]{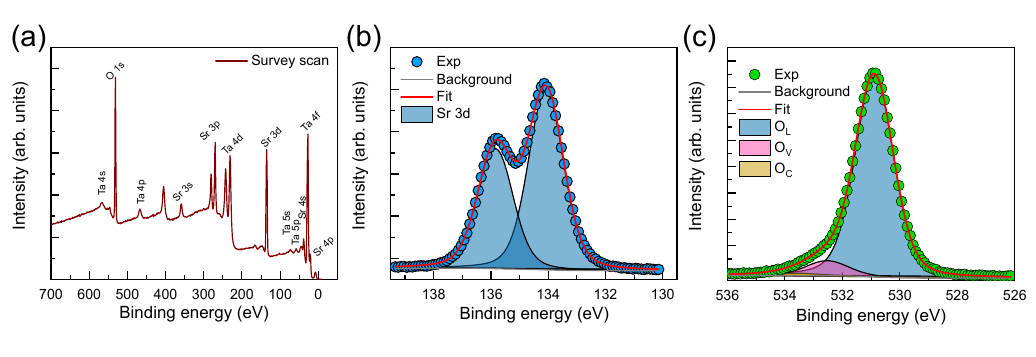}
    \caption{X-ray photoelectron spectroscopy (XPS) chemical analysis of an epitaxial $\text{SrTaO}_3$ (STA) thin film deposited under optimized growth conditions ($T_{\text{d}} = 750\ ^\circ\text{C}$ and $p_{\text{O}_2} = 3 \times 10^{-5}\text{ torr}$). (a) Wide-energy XPS survey spectrum confirming the elemental composition of the STA film (Sr, Ta, and O) and the absence of unintended foreign impurities. (b) High-resolution core-level XPS spectrum of the Sr $3d$ peak. The spectrum is deconvoluted into two distinct spin-orbit doublets ($3d_{5/2}$ and $3d_{3/2}$).
    (c) High-resolution XPS spectrum of the O $1s$ core level, deconvoluted into three distinct oxygen components: lattice oxygen ($\text{O}_{\text{L}}$), oxygen-vacancy-related defects ($\text{O}_{\text{V}}$), and surface-chemisorbed oxygen species ($\text{O}_{\text{C}}$).}
    \label{FigS6-XPS}
\end{figure}

\clearpage
\section {Temperature dependence of the longitudinal resistivity, $\rho(T)$, for epitaxial STA thin film}\label{RT}
\begin{figure}[htbp]
    \centering
    \includegraphics[width=1.0\linewidth]{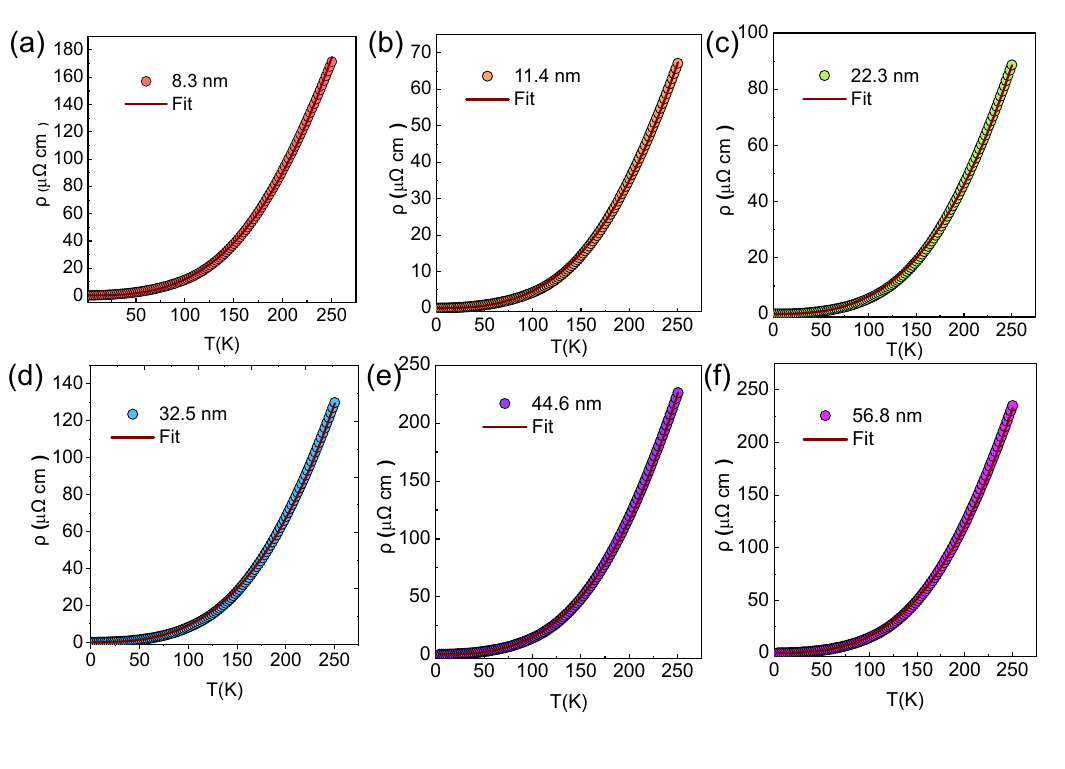}
    \caption{ Temperature dependence of the longitudinal resistivity, $\rho(T)$, for epitaxial STA thin films with thicknesses ranging from $8.3\text{ to }56.8\text{ nm}$ across the $2\text{--}250\text{ K}$ temperature window. The solid lines represent numerical fits to the experimental data using the relation $\rho(T) = \rho_0 + AT^2 + BT^3$.}
    \label{FigS7-RT-Fit}
\end{figure}

To accurately capture the temperature dependence of the resistivity across the full $2\text{--}250\text{ K}$ range, the experimental data were modeled using the relation $\rho(T) = \rho_0 + AT^2 + BT^3$. In this expression, the $T^2$ term (governed by the coefficient $A$) accounts for electron-electron ($e\text{--}e$) scattering, while the $T^3$ term (governed by the coefficient $B$) represents electron-phonon ($e\text{--}\text{ph}$) interactions. At very low temperatures ($T < 25\text{ K}$), the electron-phonon contribution becomes negligible, and the resistivity is well-described by the purely Fermi-liquid relation $\rho(T) = \rho_0 + AT^2$. The corresponding numerical fits for STA thin films of varying thicknesses are presented in Fig. S7, with the extracted fitting parameters tabulated in Table S1. Notably, the obtained values for the electron-electron correlation coefficient $A$ are in excellent agreement with those reported for other metallic transition metal oxides, such as $\text{SrNbO}_3$, $\text{SrMoO}_3$, and $\text{SrVO}_3$.
\begin{table}[hthp]
\centering
\caption{Summary of fitting parameters}
\begin{tabular}{|c|c|c|c|}
\hline
\rowcolor{lightblue} 
\textbf{Thickness (nm)} & \textbf{$\rho_0$ ($\mu \Omega$-cm)} & \textbf{A ($\mu \Omega-cmK^{-2}$)} & \textbf{B ($\mu \Omega-cmK^{-3}$)} \\ 
\hline
\rowcolor{lightgray}
8.3 & 6.81 $\times$ $10^{-2}$ & 1.14 $\times$ $10^{-4}$ & 0.11 $\times$ $10^{-6}$  \\ 
\hline
\rowcolor{lightgray}
11.4 & 3.53 $\times$ $10^{-2}$ & 0.71 $\times$ $10^{-4}$ & 4.01 $\times$ $10^{-6}$  \\ 
\hline
\rowcolor{lightgray}
22.3 & 8.98 $\times$ $10^{-2}$ & 1.0 $\times$ $10^{-4}$ & 5.23 $\times$ $10^{-6}$  \\ 
\hline
\rowcolor{lightgray}
32.5 & 8.98 $\times$ $10^{-2}$ & 1.31 $\times$ $10^{-4}$ & 7.7 $\times$ $10^{-6}$  \\ 
\hline
\rowcolor{lightgray}
44.6 & 1.85 $\times$ $10^{-1}$ & 1.10 $\times$ $10^{-4}$ & 0.14 $\times$ $10^{-6}$  \\ 
\hline
\rowcolor{lightgray}
56.8 & 1.38 $\times$ $10^{-1}$ & 2.11 $\times$ $10^{-4}$ & 0.14 $\times$ $10^{-6}$  \\ 
\hline
\rowcolor{lightgray}
\end{tabular}
\end{table}

\clearpage
\section{Weak anti-localization (WAL) analysis
for different thicknesses}\label{WAL}

\begin{figure}[htb]
    \centering
    \includegraphics[width=1.0\linewidth]{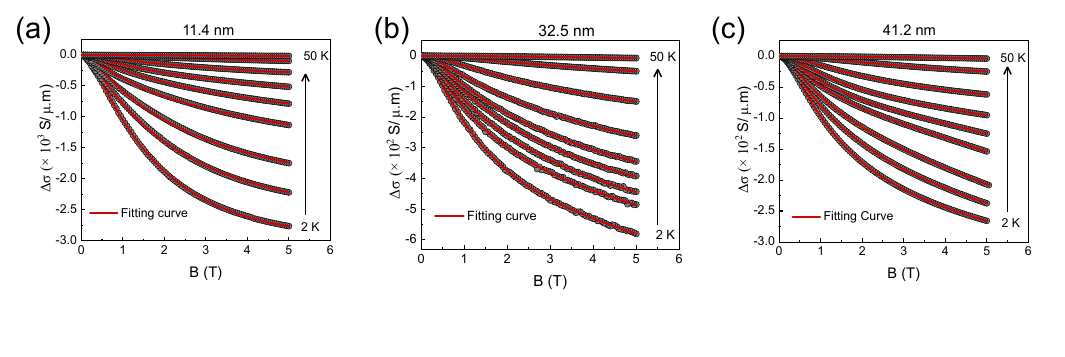}
    \caption{Magnetic field dependence of the magnetoconductance change, $\Delta\sigma_{xx}(B)$, measured across the temperature range of $2\text{ to }50\text{ K}$ for epitaxial $\text{SrTaO}_3$ (STA) thin films with thicknesses of (a) $11.4\text{ nm}$, (b) $32.5\text{ nm}$, and (c) $41.2\text{ nm}$. The solid red lines represent numerical fits to the experimental data using the Hikami-Larkin-Nagaoka (HLN) weak antilocalization model.}
    \label{FigS8-WAL-fit-all}
\end{figure}

\clearpage
\section{High-temperature Hall effect characterization of epitaxial STA thin films.}\label{Hall highT}

\begin{figure}[htb]
    \centering
    \includegraphics[width=1.0\linewidth]{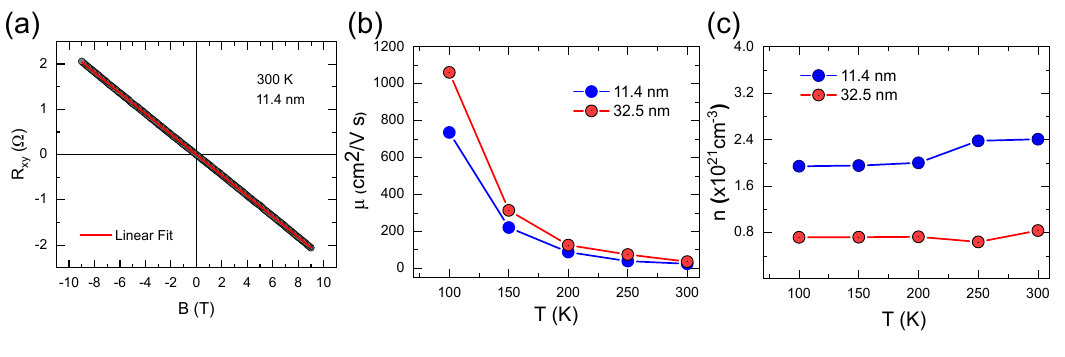}
    \caption{(a) Magnetic field dependence of the transverse Hall resistance for an $11.4\text{-nm}$-thick STA film measured at $T = 300\text{ K}$. The strictly linear field response with a negative slope confirms single-band, electron-type transport. (b) Temperature dependence of the carrier mobility across the $100\text{--}300\text{ K}$ range for $11.4\text{-nm}$ and $32.5\text{-nm}$ STA thin films, demonstrating a monotonic increase as the temperature is lowered. c) Temperature dependence of the carrier density over the $100\text{--}300\text{ K}$ range for the $11.4\text{-nm}$ and $32.5\text{-nm}$ STA films. The carrier density remains nearly temperature-independent with a magnitude on the order of $\sim 10^{21}\text{ cm}^{-3}$. }
    \label{fig-highT-Hall}
\end{figure}

\end{widetext}

\end{document}